\documentclass[sigplan,10pt,nonacm,pbalance=false]{acmart}
\IfFileExists{libertine.sty}{}{\microtypesetup{expansion=false}}
\setcopyright{none}
\begin{document}
\title[PAIR-V: Probe-Guided LLVM Backend Optimization]{PAIR-V: A Probe-Guided Agent for Optimizing Instruction Sequences and Register Use in LLVM}
\settopmatter{authorsperrow=3}
\newcommand{\pairvShanghaiAffiliation}{\affiliation{%
  \department{School of Communication and Information Engineering}
  \institution{Shanghai University}
  \city{Shanghai}
  \country{China}}}
\author{Xiaoxiao Chen}
\email{xxxc@shu.edu.cn}
\pairvShanghaiAffiliation
\author{Yihao Shen}
\email{shenyihao@shu.edu.cn}
\pairvShanghaiAffiliation
\author{Shan Cao}
\email{cshan@shu.edu.cn}
\pairvShanghaiAffiliation
\author{Zhiyuan Jiang}
\email{jiangzhiyuan@shu.edu.cn}
\pairvShanghaiAffiliation
\author{Sheng Zhou}
\email{sheng.zhou@tsinghua.edu.cn}
\affiliation{%
  \department{Department of Electronic Engineering}
  \institution{Tsinghua University}
  \city{Beijing}
  \country{China}}
\author{Xueying Guo}
\email{guoxueying@deeptranscend.com}
\affiliation{\institution{DeepTranscend Ltd.}\city{}\country{}}
\renewcommand{\shortauthors}{Chen et al.}

\begin{abstract}
{\emergencystretch=2em\relax As the microarchitectures of vector processors evolve to meet application needs, adapting compiler backends to exploit these changes requires substantial manual effort.
We present PAIR-V, a probe-guided agent that automates LLVM backend optimization for vector processors through two complementary modules.
The optimization opportunity identification module uses the target RTL to construct contrastive probes that compare the cycle counts of different, functionally equivalent instruction sequences.
The false-dependence diagnosis module examines machine code after register allocation to test whether physical register reuse limits the gains from instruction scheduling.
Using these findings and recurring patterns in workload code, the agent decides what to change in the backend and implements those changes as reusable patches.
It refines the patches using correctness checks, machine-code inspection, and cycle measurements.
With a budget of eight optimization rounds per target, the agent reduced LDPC decoding cycles by 33.20\%--71.44\% relative to the respective LLVM \texttt{-O3} baselines in RTL simulations of four RISC-V vector processors: Ara, Venus, Saturn, and Spatz. We also observed cycle reductions on other communications workloads and on AI inference kernels. On all four targets, the agent with both modules enabled achieved a lower best-case decoding cycle count than either single-module variant or a direct agent given the same access to RTL, workload code, and performance feedback.\par}
\end{abstract}

\ccsdesc[500]{Software and its engineering~Compilers}

\keywords{compiler backend optimization, RISC-V vector processors, LLM agents, LLVM}

\maketitle
\section{Introduction}
\begin{figure*}[t]
\centering
\includegraphics[width=\textwidth]{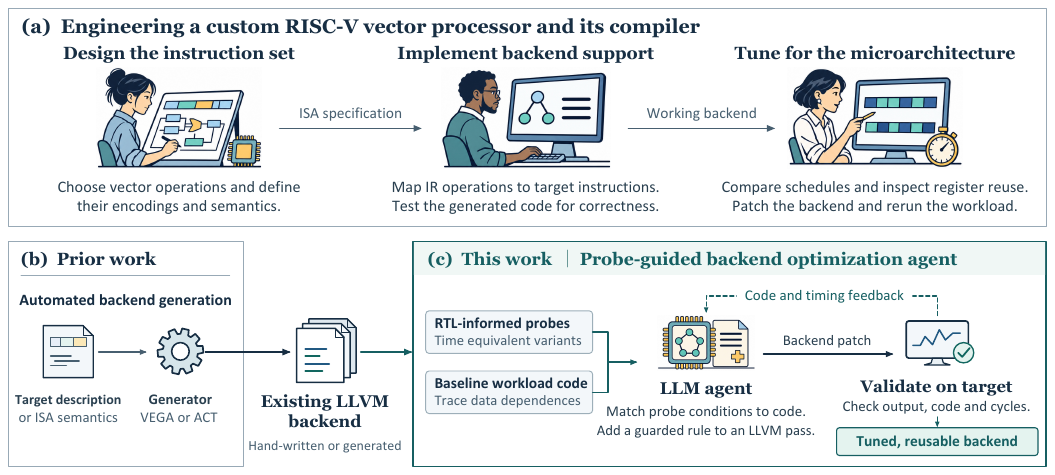}
\caption{Compiler development for a custom RISC-V vector processor and the scope of this work. (a) From ISA design and backend support to microarchitectural tuning. (b) Backend generation from a target specification. (c) Starting from an existing backend, our agent uses contrastive probes and workload code to generate a backend patch and validate it on the target.}
\Description{The starting LLVM backend may be handwritten or generated. RTL-informed probe timings and data dependences in baseline workload code guide an agent in adding a guarded backend rule. Output, code, and timing checks provide feedback.}
\label{fig:intro-scope}
\end{figure*}

{\emergencystretch=2em\relax
Programmable accelerators such as neural processing units (NPUs)~\cite{liu2016cambricon}, matrix accelerators~\cite{genc2021gemmini}, and vector processing units (VPUs)~\cite{minervini2023vitruvius} use specialized instruction sets and microarchitectures to meet the throughput and latency requirements of their target workloads~\cite{zhou2024sayram,wang2025speed}. We focus on compiler backend optimization for VPUs, where differences in the organization of execution units and datapaths can favor different instruction orders for the same set of vector operations~\cite{zhao2024saturn}. Our goal is to optimize existing compiler backends so that the code they generate makes fuller use of the parallelism available on each target VPU. Figure~\ref{fig:intro-scope}(a) illustrates the corresponding compiler development process for a custom RISC-V vector processor. Hardware designers first define the encodings and semantics of the vector instructions, and compiler developers then use these specifications to map operations in the intermediate representation to target instructions~\cite{xu2025zoozve,vanKempen2024seal5} and verify the generated code. Even when the backend can generate correct code, developers must still decide how to organize computations, order instructions, and assign physical registers to exploit the parallelism available on the target processor.\par}

{\emergencystretch=2em\relax Prior work supports compiler adaptation through backend construction, code generation optimization, and performance modeling. Figure~\ref{fig:intro-scope}(b) illustrates how backends are generated from hardware specifications: systems such as VEGA~\cite{wang2025vega} and ACT~\cite{jain2025act} automatically generate backend code from target descriptions or instruction set specifications. In an existing backend, LLVM can use the target processor's scheduling model to order instructions~\cite{llvmRISCV}; other approaches solve instruction scheduling and register allocation jointly under given resource and dependence constraints~\cite{castaneda2019unison}. In performance modeling, prior work uses microbenchmark measurements to infer how instructions use execution resources~\cite{abel2019uops,ritter2020pmevo} or uses measurements to calibrate the parameters of existing performance models~\cite{renda2020difftune}. When the microarchitecture changes, however, completing the final step in Figure~\ref{fig:intro-scope}(a) still requires developers to examine the code the compiler generates for real workloads, identify optimization opportunities the current backend misses, and decide what to change.\par}

Turning microarchitectural knowledge into a backend optimization requires identifying a code-generation decision worth changing and then modifying the rule that governs it. Recent work examines the second task by giving coding agents a reported missed optimization and asking them to patch LLVM~\cite{guan2026patching,xu2026peepholebench}. When tuning a backend for a particular vector processor, developers often have to identify the opportunity themselves. This requires understanding when a change to an instruction sequence or register assignment may reduce cycles, and whether those conditions recur in the workload. Can an agent use evidence from the hardware and the workload to discover such opportunities and implement them as reusable LLVM backend rules?

We present PAIR-V, a probe-guided agent for optimizing LLVM backends for vector processors. As Figure~\ref{fig:intro-scope}(c) shows, PAIR-V starts from an existing backend. It constructs contrastive probes from the target processor's register-transfer-level (RTL) design and compares functionally equivalent instruction sequences in RTL simulation to determine which form takes fewer cycles under the tested conditions. The agent analyzes the code the baseline backend generates for real workloads, traces its data dependences, and uses patterns in the workload code to select among the optimization opportunities revealed by the probes. Even when the backend emits a favorable instruction order, physical register reuse can still limit overlap between otherwise independent operations. PAIR-V inspects the machine code after register allocation and tests an alternative register assignment while holding instruction order fixed to determine whether removing a false dependence improves workload performance. It then implements the selected transformations as reusable LLVM backend patches, recompiles the workload, verifies that the intended transformations appear in the final machine code, checks the workload output against the reference result, and measures execution cycles.

We evaluate PAIR-V on four RISC-V vector processors, Ara~\cite{perotti2022newara}, Venus~\cite{jiang2025wirelessbaseband}, Saturn~\cite{zhao2024saturn}, and Spatz~\cite{cavalcante2022spatz}, with a budget of eight optimization rounds per target. For low-density parity-check (LDPC) decoding at lifting factor $Z_c=384$, the optimized backends reduce RTL simulation cycles by 33.20\%--71.44\% relative to each target's original LLVM \texttt{-O3} backend. Comparing the best correct candidate among the first eight formal submissions in each setting, we find that on all four targets, the full agent achieves a lower decoding cycle count than either single-module variant or a direct agent with the same access to RTL, workload code, and performance feedback. On each target, the same optimized backend also reduces cycles at two other LDPC lifting factors. We also observe cycle reductions on all three additional communications kernels and all four AI inference operators across the four targets.

\begin{figure*}[t]
\centering
\includegraphics[width=\textwidth]{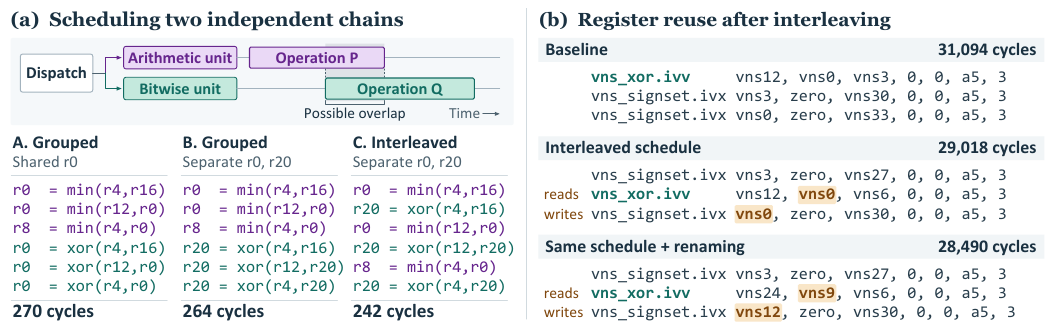}
\caption{Scheduling and register reuse on Venus. (a) MIN and XOR execute on CAU and BitALU, respectively. A--B changes temporary register assignment; B--C changes instruction order. The timeline illustrates potential overlap. (b) LDPC code excerpts show a WAR dependence after interleaving and its removal through register reassignment at fixed instruction order. Timings cover complete probes in (a) and complete decoding runs in (b); highlighted accesses do not denote measured stalls.}
\Description{MIN and XOR map to distinct Venus execution units, CAU and BitALU. Three probe variants compare grouped execution with a shared temporary, grouped execution with separate temporaries, and interleaved execution with separate temporaries, taking 270, 264, and 242 cycles. LDPC builds take 31,094, 29,018, and 28,490 cycles. After interleaving, XOR reads vns0 and a later sign-setting instruction writes vns0. With the instruction order unchanged, register reassignment changes these accesses to vns9 and vns12, removing the WAR dependence.}
\label{fig:venus-motivation}
\end{figure*}

This paper makes three contributions.
\begin{itemize}
\setlength{\emergencystretch}{2em}
\item \textbf{Identifying optimization opportunities in instruction sequences and register use.} PAIR-V uses the target RTL to design controlled comparisons of semantically equivalent instruction sequences. It measures how changes in instruction order, data-dependence structure, or the live ranges of intermediate values affect execution cycles. When it identifies a false dependence after register allocation, it varies only the physical register assignment, holding instruction order fixed, to test whether register reuse limits the gains from scheduling.
\item \textbf{Turning diagnostic findings into reusable LLVM backend rules.} PAIR-V matches diagnostic findings to recurring patterns in workload code and traces the same computation across compiler stages to locate the backend decision to change. PAIR-V consults a target-independent optimization handbook to select a transformation and encodes its preconditions in the backend patch so that the same rule can apply to other code that satisfies them.
\item \textbf{Refining backend optimization decisions through validation feedback.} PAIR-V checks workload outputs against reference results and measures execution cycles. It retains patches that preserve the reference output and reduce cycles, then uses evidence from both successful transformations and unsuccessful attempts to guide subsequent rounds.
\end{itemize}

\begin{figure*}[t]
\centering
\includegraphics[width=\textwidth]{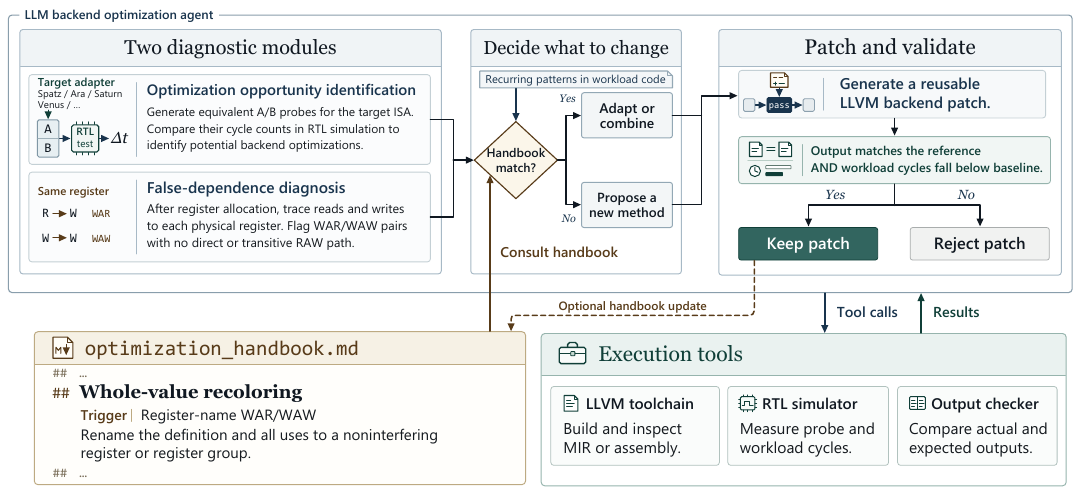}
\caption{Overview of the backend optimization agent. Contrastive probes identify target-specific preferences, and post-allocation analysis checks for register-name dependences in the emitted code. The handbook supplies candidate transformations and their legality conditions. The agent uses workload evidence to choose where to modify LLVM and retains a patch only when the workload matches the reference output and runs in fewer RTL cycles.}
\Description{An optimization handbook supplies candidate transformations and legality conditions. The agent combines probe-guided discovery with post-allocation diagnosis, then uses the LLVM toolchain, an RTL simulator, and an output checker to inspect code, compare outputs, and measure cycles. Tool feedback guides patch revision; the agent retains a correct, faster patch or returns the baseline backend.}
\label{fig:probe-guided-backend}
\end{figure*}

\section{Background and Motivating Example}
For the same application, a compiler can generate semantically equivalent code with different instruction orders, data dependences, and physical register assignments. Which implementation runs faster depends on the target microarchitecture, including which functional units execute the instructions and which operations can overlap. Even when two vector processors support the same instructions, a transformation that improves performance on one may offer less benefit on the other.

{\emergencystretch=2em\relax We use Venus to illustrate how instruction order and register assignment affect performance. Figure~\ref{fig:venus-motivation}(a) shows a constructed example with two independent computation chains, one performing vector minimum (MIN) operations and the other performing bitwise exclusive OR (XOR). The operations use different functional units, so interleaving the chains may allow some operations to overlap. However, the fact that neither chain uses the other's results does not mean that their machine instructions can be freely interleaved: register reuse may impose additional ordering constraints. Variant A completes the MIN chain before starting the XOR chain and uses the same temporary register, \texttt{r0}, for both chains. It takes 270 cycles. Moving the first XOR ahead of the second MIN would overwrite a value that the MIN still needs. Variant B keeps the same instruction order and assigns the XOR chain a separate temporary register, \texttt{r20}. It takes 264 cycles, and the separate registers make interleaving legal. Variant C keeps B's register assignment and interleaves the two chains, reducing execution time to 242 cycles. Because B and C differ only in instruction order, this comparison shows that interleaving is faster for this example on Venus. The timeline illustrates possible overlap, and the cycle counts cover each complete variant.\par}

Figure~\ref{fig:venus-motivation}(b) shows the effect of these changes on a low-density parity-check (LDPC) decoding workload. On the same input, the LLVM \texttt{-O3} baseline takes 31,094 cycles, and locally interleaving instructions reduces execution time to 29,018 cycles. In the interleaved code, an XOR instruction reads \texttt{vns0}, and a later sign-setting instruction writes to the same register. Register reuse requires the write to follow the read, creating a false write-after-read (WAR) dependence. With the instruction order fixed, reassigning physical registers makes the XOR read \texttt{vns9} and the sign-setting instruction write \texttt{vns12}, removing the dependence shown in the figure. The complete decode then takes 28,490 cycles. The 528-cycle difference is measured across the two complete decoder builds, and the highlighted WAR dependence is one example of a dependence removed by register reassignment.

{\emergencystretch=2em\relax To turn local improvements like these into reusable backend optimizations, developers must understand the target microarchitecture, identify applicable patterns in workload code, and verify that each transformation preserves correctness and improves performance. These analyses and checks often need to be repeated for each target, requiring time and hardware expertise. To reduce this manual effort, the next section presents an agent framework that discovers optimization opportunities for the target microarchitecture and implements applicable transformations as reusable LLVM backend patches.\par}

\section{PAIR-V: A Probe-Guided Agent for Backend Optimization}
The Venus example in Section~2 raises two questions. Which equivalent code forms run faster on the target processor, and do the corresponding optimization opportunities arise in real workloads? Even when the instruction order favors parallel execution, can physical register reuse still limit the gains from scheduling? As Figure~\ref{fig:probe-guided-backend} shows, PAIR-V addresses these questions with two complementary forms of diagnosis. It uses the target RTL to select instructions for shared probe templates, measures the cycle counts of functionally equivalent instruction sequences, and examines code generated by the baseline backend to determine whether the opportunities revealed by the probes occur in the workload. Even when the instructions appear in the order favored by a scheduling probe, physical register reuse can limit overlap between otherwise independent instructions. PAIR-V therefore inspects post-allocation machine code for false dependences caused by register reuse. When necessary, it holds the instruction order fixed and compares cycle counts before and after register renaming to test whether removing a false dependence improves performance.

Among the optimization opportunities identified by the probes, PAIR-V prioritizes those that recur in the baseline workload code, then consults the optimization handbook for transformations that apply under those conditions. The agent can adapt or combine existing transformations or propose a new one when no entry applies. It traces the matched computation across LLVM stages to find where the backend makes the relevant decision and implements a reusable patch at that stage. After recompiling the workload, PAIR-V checks whether the intended change appears in the final machine code. It uses RTL simulation to verify the workload output and measure execution cycles. These checks guide the next revision. PAIR-V retains a patch only when the output matches the reference and the workload takes fewer cycles than the baseline.

{\emergencystretch=2em\relax Sections~\ref{sec:probe-design} and~\ref{sec:probe-instantiation} describe the shared probe templates and how PAIR-V instantiates and validates them on each target. Section~\ref{sec:register-diagnosis} describes how PAIR-V diagnoses false dependences after register allocation and tests whether physical register reuse limits instruction overlap. Section~\ref{sec:backend-transformations} explains how PAIR-V combines both diagnostic results with workload evidence to select transformations, implement backend rules, and refine them using validation feedback.\par}

\begin{table*}[t]
\caption{Controlled conditions and representative instruction sequences for the five probe families.}
\label{tab:front-probes}
\centering
\setlength{\tabcolsep}{0pt}
\begin{tabular*}{\textwidth}{@{\extracolsep{\fill}}p{.178\textwidth}p{.288\textwidth}p{.238\textwidth}p{.238\textwidth}@{}}
\toprule
\textbf{Probe family} & \textbf{Controlled conditions} & \textbf{Variant A} & \textbf{Variant B} \\
\midrule
\raggedright F1. Dependence depth & \raggedright Same six inputs, five XORs, and final result. & $u \gets ((a \oplus b) \oplus c) \oplus d$\newline $r \gets (u \oplus e) \oplus f$ & $u \gets (a \oplus b) \oplus (c \oplus d)$\newline $r \gets u \oplus (e \oplus f)$ \tabularnewline
\addlinespace[2pt]
\raggedright F2. Cross-unit scheduling & \raggedright Independent chains on distinct units; fixed within-chain order and register assignment. & $A_1;\ A_2;\ B_1;\ B_2$ & $A_1;\ B_1;\ A_2;\ B_2$ \tabularnewline
\addlinespace[2pt]
\raggedright F3. Scheduling unequal chains & \raggedright Independent long chain $L$ and short chains $S,T$; all three heads are ready. & $S_1;\ T_1;\ L_1;\ S_2;\ T_2;\ L_2$\newline $L_3 \ldots L_6$ & $L_1;\ S_1;\ T_1;\ L_2;\ S_2;\ T_2$\newline $L_3 \ldots L_6$ \tabularnewline
\addlinespace[2pt]
\raggedright F4. Live ranges and rematerialization & \raggedright Two uses separated by $W$; $x$ and $y$ remain available at the second use. & $t \gets x \oplus y;\ \mathrm{use}(t);\ W$\newline $\mathrm{use}(t)$ & $t \gets x \oplus y;\ \mathrm{use}(t);\ W$\newline $t' \gets x \oplus y;\ \mathrm{use}(t')$ \tabularnewline
\addlinespace[2pt]
\raggedright F5. Interleaving memory operations and computation & \raggedright Fixed scalar address definition and first use of $v$; $C_1,C_2$ are independent of this chain. & $p \gets \mathit{base}+\mathit{off}$\newline $C_1;\ C_2$\newline $v \gets \mathrm{vload}\,[p];\ \mathrm{use}(v)$ & $p \gets \mathit{base}+\mathit{off}$\newline $v \gets \mathrm{vload}\,[p]$\newline $C_1;\ C_2;\ \mathrm{use}(v)$ \tabularnewline
\bottomrule
\end{tabular*}\par\smallskip
\begin{minipage}{\textwidth}\raggedright
\emph{Notation:} Subscripts give the order within a chain; $\oplus$ denotes XOR; $W$ is the same independent instruction sequence in both variants; $\mathrm{use}(t)$ consumes $t$.
\end{minipage}
\end{table*}

\subsection{Shared Contrastive Probe Templates}
\label{sec:probe-design}
{\emergencystretch=2em\relax The prompts provide PAIR-V with the same probe templates across targets. Each template specifies the code forms to compare and the conditions under which the comparison holds. Table~\ref{tab:front-probes} shows the five probe families covering expression dependence depth, scheduling across execution units, scheduling chains of unequal length, live ranges and rematerialization of intermediate values, and interleaving memory operations and computation.\par}

The controls depend on the decision under test. A scheduling comparison fixes the instructions and their operands and varies only their order. A rematerialization comparison allows one variant to recompute an intermediate value before a later use to test whether a shorter live range offsets the extra computation.

\noindent\textbf{F1. Dependence depth.} These probes compare cycle counts for the same expression at different dependence depths while holding the operation type, operation count, and result fixed. In Table~\ref{tab:front-probes}, both variants perform five XORs. A arranges them in a five-operation dependence chain; B arranges them in a balanced tree, reducing the longest chain to three operations.

\noindent\textbf{F2. Cross-unit scheduling.} This probe preserves the dependence graph and tests whether independent chains on different units run faster when grouped or interleaved. Both variants use the same instructions and physical registers, preserve the order within each chain, and avoid cross-chain dependences from temporary register reuse. Only the order between chains changes.

{\emergencystretch=2em\relax \noindent\textbf{F3. Scheduling unequal chains.} This probe uses three independent instruction chains: a six-operation long chain $L$ and two short chains $S$ and $T$ of two operations each. All three chain heads are ready, and both variants preserve the order within each chain. In each of the first two rounds, A takes one instruction from each chain in the order $S,T,L$, whereas B uses $L,S,T$. Both variants then append the remaining instructions from $L$.\par}

\noindent\textbf{F4. Live ranges and rematerialization.} Two comparisons distinguish whether shorter live ranges help without extra computation and whether they still help when a value must be recomputed. The first keeps the operations and their counts fixed. One variant produces several intermediates before using them; the other moves uses closer to their definitions where dependences permit. Table~\ref{tab:front-probes} shows the second comparison: one variant retains an intermediate until its next use, whereas the other recomputes it just before that use. This comparison tests whether the benefit of the shorter live range outweighs the cost of recomputation.

\noindent\textbf{F5. Interleaving memory operations and computation.} These probes vary the position of a memory instruction relative to independent computation while respecting address dependences. For a vector load, both variants fix the positions of the scalar instruction that computes the address and the instruction that first uses the loaded value. A places the independent computation before the load. B moves only the load, placing it immediately after the address definition so that the same computation falls between the load and its first use. Both preserve the true dependence from the scalar address calculation to the vector load.

\subsection{Instantiating and Validating Probes on Each Target}
\label{sec:probe-instantiation}
The templates in Section~\ref{sec:probe-design} specify which code forms to compare and which conditions to hold fixed. For each template, PAIR-V selects target instructions and builds two probe variants that can run on the processor. To find instructions that meet the template's resource requirements, PAIR-V identifies the execution units enabled in the target RTL configuration and traces each supported vector instruction through the dispatch logic. The resulting map records each instruction's primary execution unit, any additional resources it needs, and when it needs them. PAIR-V uses this map both to select representative instructions for a probe and to find other instruction combinations with similar resource requirements in workload code. If the target cannot meet the template's conditions, PAIR-V marks the probe as inapplicable.

{\emergencystretch=2em\relax Consider the cross-unit scheduling probe (F2) on Venus. The template requires two independent instruction chains that use different primary execution units. The RTL maps vector minimum (\texttt{VMIN}) to the arithmetic unit and vector bitwise XOR (\texttt{VXOR}) to the bitwise unit. PAIR-V builds one chain of minimum operations and one chain of XORs. It keeps the operands, physical register assignments, and instruction order within each chain fixed. Only the order between chains varies. In Figure~\ref{fig:venus-motivation}(a), variant B places all instructions from one chain before those from the other, while variant C interleaves the two chains.\par}

PAIR-V inspects the final machine code to verify that the variants still differ in the way the template specifies. If compilation removes that difference, the comparison cannot answer the template's question. PAIR-V runs both variants in RTL simulation with the same target configuration, inputs, vector length, element width, and timing boundaries. It compares cycle counts only after verifying that both variants produce the same observable results. If the comparison is valid and neither variant is measurably faster, the probe shows no advantage for either form under the tested conditions.

If one variant takes fewer cycles, PAIR-V searches the code generated by the baseline backend for workload patterns that meet the conditions for the same transformation. For example, if interleaving is faster in F2, PAIR-V uses data dependences and the resource map to find chains that use different primary units and can legally be interleaved. It also checks whether the chains compete for other shared resources. Such chains may use different opcodes from those in the probe. PAIR-V prioritizes recurring patterns and measures cycle counts for the full workload to verify any performance gain.

\subsection{Diagnosing False Register Dependences after Register Allocation}
\label{sec:register-diagnosis}
Scheduling probes hold physical register assignments fixed to determine which instruction order takes fewer cycles. In a workload, the benefit of that order also depends on how the compiler assigns physical registers. The register allocator may assign values with disjoint live ranges to the same physical register, introducing false dependences that limit overlap between otherwise independent instructions.

PAIR-V traces physical register reads and writes in post-allocation machine code to identify two kinds of name dependence: a later instruction overwrites a register read by an earlier instruction (write after read, WAR), or two instructions write distinct values to the same register (write after write, WAW). If the later instruction depends on the earlier instruction's result through a direct or indirect def-use chain, renaming alone cannot make them independent. For loads and stores, PAIR-V records the register accesses of the scalar address calculation separately from those of the memory instruction, preserving the true dependence from the address definition to its use by the memory instruction.

A name dependence does not by itself imply a performance penalty. To test its effect, PAIR-V holds instruction order fixed and renames a value at its definition and all its uses to an available physical register or register group that does not conflict with other live values. PAIR-V treats this reuse as a backend optimization opportunity for the workload only if the renamed code produces the reference output and reproducibly reduces workload cycles relative to the original register assignment.

\subsection{From Diagnostic Evidence to Reusable LLVM Backend Transformations}
\label{sec:backend-transformations}

PAIR-V selects optimization opportunities using probe results, recurring patterns in code generated by the baseline backend, and evidence of false register dependences. For each opportunity, it must determine which transformation the compiler can apply and under what conditions that transformation is safe. To guide this choice, we provide PAIR-V with an optimization handbook. Each entry describes a backend transformation, its triggering conditions, the constraints required to preserve program semantics, and the expected change in the generated code.

PAIR-V looks for a handbook entry that matches the diagnosis. For example, if the fixed-order comparison in Section~3.3 shows that register reassignment reproducibly reduces workload cycles, PAIR-V considers the \emph{whole-value recoloring} entry in Figure~3. It checks that a replacement register or register group is available throughout the value's live range and that the definition and all uses can be renamed consistently. PAIR-V can adapt an existing transformation to the target or combine transformations that address different constraints. If no entry applies, the agent can propose a new transformation, specify its triggering conditions, legality constraints, and expected effect, and implement it as a candidate backend patch.

To locate the patch site, PAIR-V traces the same workload computation across stages of the baseline LLVM compiler to identify where the relevant code-generation decision is made or revised. If an existing pass makes that decision, PAIR-V modifies the corresponding rule. If a new pass is needed, the agent places it at a stage where the information required to establish legality is available and the decision can still be changed. The patch tests properties of the code, such as the operations involved, their dependences, or value liveness. The same target backend can then apply the transformation when compiling other code that satisfies these conditions.

Consider the unequal-chain scheduling probe (F3 in Table~1). Suppose the probe favors scheduling the head of a long chain first, but a short-chain instruction appears first in the workload assembly. Whether this observation warrants changing the scheduler depends on which instructions were ready when it made that choice. If the long-chain head still had an unscheduled predecessor, increasing its priority among ready instructions would have no effect. If both heads were ready and the scheduler chose the short chain, its ranking rule is a candidate patch site. If the long chain already came first immediately after scheduling, the agent can trace the two instructions through subsequent passes to locate where their order changed.

After recompilation, PAIR-V rejects a candidate if the workload output differs from the reference. If the output is correct but the final machine code does not exhibit the intended transformation, the agent revises the patch in the next round. If the output is correct and the intended change is present, full-workload cycle counts guide the next decision. PAIR-V retains a patch that reproducibly reduces cycles relative to the baseline and may refine it within the remaining budget. Otherwise, it lowers the priority of that opportunity and explores alternatives.

When the budget is exhausted, PAIR-V returns the validated backend with the lowest workload cycle count, retaining the baseline if no candidate improves on it. After the run, a newly proposed transformation is added to the handbook for future tasks only if the final machine code exhibits the intended change, the workload output matches the reference, and repeated measurements show fewer full-workload cycles than the baseline.

\section{Evaluation}
\subsection{Experimental Setup and Evaluation Protocol}
\noindent\textbf{Target platforms and baselines.} We evaluate the same agent framework on four RISC-V-based vector processors: Ara, Saturn, Spatz, and Venus. Each target retains its native hardware configuration (Table~\ref{tab:eval-platforms}). Its baseline is the code generated by the existing LLVM backend for that target at \texttt{-O3}.

\begin{table}[!t]
\caption{Evaluation platforms and RTL simulators.}
\label{tab:eval-platforms}
\centering
\small
\setlength{\tabcolsep}{0pt}
\begin{tabular*}{\columnwidth}{@{}l@{\extracolsep{\fill}}ll@{}}
\toprule
\shortstack[l]{\textbf{Target}\\(XLEN, ISA)} & \shortstack[l]{\textbf{Vector registers}\\\textbf{and integer execution}} & \shortstack[l]{\textbf{RTL}\\\textbf{simulator}} \\
\midrule
\shortstack[l]{Ara\\(RV64, V)} & \shortstack[l]{VLEN: 4,096 bits\\$4 \times 64$-bit lanes} & Verilator \\
\addlinespace[2pt]
\shortstack[l]{Saturn\\(RV64, V)} & \shortstack[l]{VLEN: 256 bits\\128-bit datapath} & Verilator \\
\addlinespace[2pt]
\shortstack[l]{Spatz\\(RV32, Zve32f)} & \shortstack[l]{VLEN: 512 bits\\One 32-bit IPU per VFU} & Verilator \\
\addlinespace[2pt]
\shortstack[l]{Venus\\(RV32, \texttt{zvenus})} & \shortstack[l]{128 register rows\\16 lanes} & Synopsys VCS \\
\bottomrule
\end{tabular*}
\end{table}

\noindent\textbf{Workloads.} We use 5G NR LDPC decoding as our primary workload. The decoder uses base graph 1 (BG1) with a nominal code rate of $1/3$. Lifting factors $Z_c$ of 128, 256, and 384 correspond to code lengths of 8,448, 16,896, and 25,344 bits before rate matching, respectively~\cite{3gpp2020ts38212}. In each configuration, the 8-bit fixed-point layered min-sum decoder performs one round of updates over four check layers, followed by hard decisions.

In addition to LDPC decoding, we evaluate seven operators from communications and AI. The communication operators are Polar $(64, 32)$ decoding, channel equalization, and 64-QAM soft demapping. The AI operators are GridSample, $3\!\times\!3$ convolution, LayerNorm, and scaled dot-product attention (SDPA).

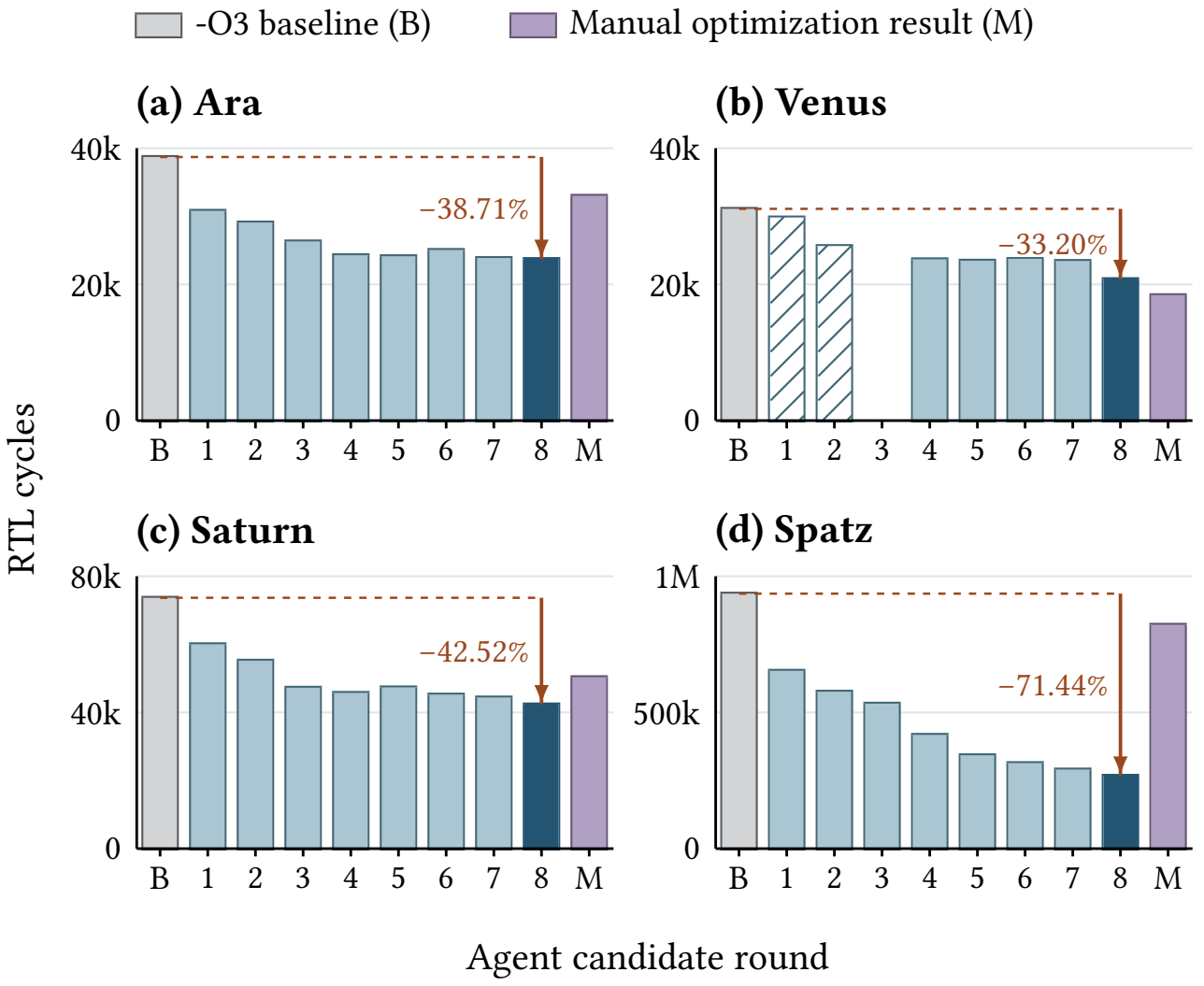
\begin{figure}[!t]
  \centering
  \begingroup
\normalfont\rmfamily
\definecolor{ldGrid}{HTML}{E1E5E7}
\definecolor{ldBlue}{HTML}{AAC6D2}
\definecolor{ldDark}{HTML}{235573}
\definecolor{ldEdge}{HTML}{426775}
\definecolor{ldBase}{HTML}{D3D4D5}
\definecolor{ldBaseEdge}{HTML}{55595D}
\definecolor{ldManual}{HTML}{B0A0C3}
\definecolor{ldManualEdge}{HTML}{655474}
\definecolor{ldAccent}{HTML}{9B471D}
\setlength{\unitlength}{1bp}
\def\ldFont#1{\fontsize{#1}{#1}\selectfont}
\def\ldTxt#1#2#3#4#5{\put(#1,#2){\makebox(0,0)[#3]{{\ldFont{#4}#5}}}}
\def\ldBox#1#2#3#4#5#6{\put(#1,#2){{\color{#5}\rule{#3bp}{#4bp}}}%
  \put(#1,#2){{\color{#6}\linethickness{.40bp}\framebox(#3,#4){}}}}
\def\ldPanel#1#2#3#4#5{%
  \ldTxt{0}{65}{l}{8.5}{\bfseries #1}%
  \multiput(0,0)(0,28){3}{{\color{ldGrid}\linethickness{.4bp}\line(1,0){98}}}%
  \ldTxt{-3.2}{0}{r}{7.3}{0}\ldTxt{-3.2}{28}{r}{7.3}{#2}\ldTxt{-3.2}{56}{r}{7.3}{#3}%
  \ldTxt{4.8}{-6}{}{7.0}{B}\ldTxt{14.6}{-6}{}{7.0}{1}\ldTxt{24.4}{-6}{}{7.0}{2}%
  \ldTxt{34.2}{-6}{}{7.0}{3}\ldTxt{44}{-6}{}{7.0}{4}\ldTxt{53.8}{-6}{}{7.0}{5}%
  \ldTxt{63.6}{-6}{}{7.0}{6}\ldTxt{73.4}{-6}{}{7.0}{7}\ldTxt{83.2}{-6}{}{7.0}{8}\ldTxt{93}{-6}{}{7.0}{M}%
  #4%
  \linethickness{.55bp}\put(0,0){\line(1,0){98}}\put(0,0){\line(0,1){56}}%
  \multiput(4.8,0)(9.8,0){10}{\line(0,-1){1.6}}%
  #5}
\def\ldBar#1#2#3#4{\ldBox{#1}{0}{6.9}{#2}{#3}{#4}}
\def\ldHatch#1#2#3{\ldBar{#1}{#2}{white}{ldEdge}%
  \put(#1,0){{\color{ldEdge}\def\line(1,1)##1{\rotatebox[origin=lb]{45}{\scalebox{1.4142}[1]{\rule{##1bp}{.42bp}}}}#3}}}
\def\ldDrop#1#2#3#4{%
  \multiput(4.8,#1)(3.15,0){25}{{\color{ldAccent}\linethickness{.48bp}\line(1,0){1.5}}}%
  \put(83.2,#1){{\color{ldAccent}\linethickness{.72bp}\vector(0,-1){#2}}}%
  \put(81,#3){\makebox(0,0)[r]{{\setlength{\fboxsep}{.35bp}\colorbox{white}{\ldFont{7.0}\color{ldAccent}#4}}}}}
\resizebox{\columnwidth}{!}{\begin{picture}(246,206)
\put(27,198){\ldBox{0}{-2}{9}{4.5}{ldBase}{ldBaseEdge}\ldTxt{12}{.3}{l}{7.5}{-O3 baseline (B)}}
\put(104,198){\ldBox{0}{-2}{9}{4.5}{ldManual}{ldManualEdge}\ldTxt{12}{.3}{l}{7.5}{Manual optimization result (M)}}
\put(4,103){\makebox(0,0){\rotatebox{90}{\ldFont{8}RTL cycles}}}
\ldTxt{132}{6}{}{8}{Agent candidate round}
\put(27,117){\ldPanel{(a) Ara}{20k}{40k}{%
\ldBar{1.35}{54.195}{ldBase}{ldBaseEdge}%
\ldBar{11.15}{43.13}{ldBlue}{ldEdge}%
\ldBar{20.95}{40.723}{ldBlue}{ldEdge}%
\ldBar{30.75}{36.837}{ldBlue}{ldEdge}%
\ldBar{40.55}{34}{ldBlue}{ldEdge}%
\ldBar{50.35}{33.793}{ldBlue}{ldEdge}%
\ldBar{60.15}{35.087}{ldBlue}{ldEdge}%
\ldBar{69.95}{33.426}{ldBlue}{ldEdge}%
\ldBar{79.75}{33.215}{ldDark}{ldDark}%
\ldBar{89.55}{46.218}{ldManual}{ldManualEdge}%
}{\ldDrop{54.195}{20.98}{43.705}{\textminus38.71\%}}}
\put(146,117){\ldPanel{(b) Venus}{20k}{40k}{%
\ldBar{1.35}{43.532}{ldBase}{ldBaseEdge}%
\ldHatch{11.15}{41.765}{\put(6,0){\line(1,1){0.9}}\put(1,0){\line(1,1){5.9}}\put(0,4){\line(1,1){6.9}}\put(0,9){\line(1,1){6.9}}\put(0,14){\line(1,1){6.9}}\put(0,19){\line(1,1){6.9}}\put(0,24){\line(1,1){6.9}}\put(0,29){\line(1,1){6.9}}\put(0,34){\line(1,1){6.9}}\put(0,39){\line(1,1){2.765}}}%
\ldHatch{20.95}{35.89}{\put(6,0){\line(1,1){0.9}}\put(1,0){\line(1,1){5.9}}\put(0,4){\line(1,1){6.9}}\put(0,9){\line(1,1){6.9}}\put(0,14){\line(1,1){6.9}}\put(0,19){\line(1,1){6.9}}\put(0,24){\line(1,1){6.9}}\put(0,29){\line(1,1){6.89}}\put(0,34){\line(1,1){1.89}}}%
\ldBar{40.55}{33.163}{ldBlue}{ldEdge}%
\ldBar{50.35}{32.878}{ldBlue}{ldEdge}%
\ldBar{60.15}{33.264}{ldBlue}{ldEdge}%
\ldBar{69.95}{32.824}{ldBlue}{ldEdge}%
\ldBar{79.75}{29.081}{ldDark}{ldDark}%
\ldBar{89.55}{25.788}{ldManual}{ldManualEdge}%
}{\ldDrop{43.532}{14.451}{36.306}{\textminus33.20\%}}}
\put(27,29){\ldPanel{(c) Saturn}{40k}{80k}{%
\ldBar{1.35}{51.572}{ldBase}{ldBaseEdge}%
\ldBar{11.15}{42.019}{ldBlue}{ldEdge}%
\ldBar{20.95}{38.641}{ldBlue}{ldEdge}%
\ldBar{30.75}{33.079}{ldBlue}{ldEdge}%
\ldBar{40.55}{32.02}{ldBlue}{ldEdge}%
\ldBar{50.35}{33.155}{ldBlue}{ldEdge}%
\ldBar{60.15}{31.672}{ldBlue}{ldEdge}%
\ldBar{69.95}{31.081}{ldBlue}{ldEdge}%
\ldBar{79.75}{29.646}{ldDark}{ldDark}%
\ldBar{89.55}{35.251}{ldManual}{ldManualEdge}%
}{\ldDrop{51.572}{21.927}{40.609}{\textminus42.52\%}}}
\put(146,29){\ldPanel{(d) Spatz}{500k}{1M}{%
\ldBar{1.35}{52.425}{ldBase}{ldBaseEdge}%
\ldBar{11.15}{36.564}{ldBlue}{ldEdge}%
\ldBar{20.95}{32.269}{ldBlue}{ldEdge}%
\ldBar{30.75}{29.81}{ldBlue}{ldEdge}%
\ldBar{40.55}{23.395}{ldBlue}{ldEdge}%
\ldBar{50.35}{19.196}{ldBlue}{ldEdge}%
\ldBar{60.15}{17.586}{ldBlue}{ldEdge}%
\ldBar{69.95}{16.265}{ldBlue}{ldEdge}%
\ldBar{79.75}{14.973}{ldDark}{ldDark}%
\ldBar{89.55}{46.027}{ldManual}{ldManualEdge}%
}{\ldDrop{52.425}{37.452}{33.699}{\textminus71.44\%}}}
\end{picture}}%
\endgroup
  \caption{LDPC decoding cycles at $Z_c=384$. The y-axis scale varies by panel. Arrows give the reduction from the original \texttt{-O3} baseline to round~8. Hatched Venus bars denote timed candidates that did not pass full validation; the gap denotes a round without RTL timing.}
  \Description{Four panels show RTL cycles for the baseline, eight candidate rounds, and the human-optimized backend on Ara, Venus, Saturn, and Spatz.}
  \label{fig:ldpc-eight-rounds}
\end{figure}

\noindent\textbf{Performance measurement.} PAIR-V optimizes the LLVM backend for each target processor independently, without access to manual patches or previous best results for that processor. For each workload, we compile both versions at \texttt{-O3}, using the original target backend for one and the PAIR-V-optimized backend for the other. We run both versions with the same inputs and timing boundaries. We use a candidate's cycle count to assess performance gains only if its output matches the reference output.

{\emergencystretch=2em\relax We measure execution cycles in RTL simulation. For Ara, Saturn, and Spatz, we count cycles over the kernel interval marked by the test harness. For Venus, we count cycles over the task interval corresponding to the kernel and sum task cycles across invocations. We report absolute cycle counts and the relative cycle reduction from the baseline,
\begin{equation}
  \frac{C_{\mathrm{base}}-C_{\mathrm{agent}}}{C_{\mathrm{base}}}.
  \label{eq:relative-cycle-reduction}
\end{equation}
For the LDPC decoding comparison, we examined each target processor’s microarchitecture and manually optimized its existing LLVM backend. When the manually optimized backend outperforms the baseline under the same conditions, we also report the fraction of the manual optimization's cycle savings recovered by PAIR-V,
\begin{equation}
  \frac{C_{\mathrm{base}}-C_{\mathrm{agent}}}{C_{\mathrm{base}}-C_{\mathrm{human}}}.
  \label{eq:manual-savings-recovery}
\end{equation}
Here, $C_{\mathrm{base}}$, $C_{\mathrm{agent}}$, and $C_{\mathrm{human}}$ are the cycle counts for the baseline, PAIR-V, and manual backends, respectively.\par}
\subsection{LDPC Decoding Performance}

We ran PAIR-V with GPT-6.2 Astra for eight optimization rounds per target. In each round, PAIR-V used probe results and workload code analysis to select a transformation and submitted the resulting LLVM backend patch as a candidate. For LDPC decoding at $Z_c=384$, Figure~\ref{fig:ldpc-eight-rounds} reports the RTL cycle count for each round's candidate when timing was available. Only candidates that passed full validation were eligible for final selection. Each panel shows absolute RTL cycle counts, with the original \texttt{-O3} backend as the baseline. We then froze the round~8 backend for each target (the best-performing candidate at $Z_c=384$) and used it across all three lifting factors.

Decoding took fewer cycles over successive rounds on all four targets, although not every round improved on its predecessor. Ara and Saturn obtained most of their gains in the first four rounds and finished at 23,725 and 42,351 cycles, respectively. On Venus, rounds~4--7 remained near 23,500 cycles before round~8 reduced the count to 20,772. Spatz improved throughout, from 652,930 cycles in round~1 to 267,377 in round~8. Compared with the original \texttt{-O3} baseline, round~8 reduced cycles by 38.71\% on Ara, 33.20\% on Venus, 42.52\% on Saturn, and 71.44\% on Spatz. On Ara, Saturn, and Spatz, code generated by PAIR-V required fewer decoding cycles than code generated by the manually optimized backends. On Venus, the agent recovered 81.44\% of the human optimization's cycle savings.

\begin{table}[!t]
  \caption{LDPC cycle reduction relative to the original \texttt{-O3} baseline at each lifting factor, using one frozen backend per target.}
  \label{tab:ldpc-size-reduction}
  \centering
  \begin{tabular*}{\columnwidth}{@{\extracolsep{\fill}}lrrr@{}}
    \toprule
    Target & $Z_c=128$ & $Z_c=256$ & $Z_c=384$ \\
    \midrule
    Ara    & 53.41\% & 45.45\% & 38.71\% \\
    Venus  & 35.25\% & 35.09\% & 33.20\% \\
    Saturn & 40.18\% & 42.66\% & 42.52\% \\
    Spatz  & 70.74\% & 71.30\% & 71.44\% \\
    \bottomrule
  \end{tabular*}
\end{table}

Table~\ref{tab:ldpc-size-reduction} shows that each frozen backend reduced decoding cycles at all three lifting factors. The reduction on Spatz varied by less than one percentage point; on Ara, it ranged from 38.71\% at $Z_c=384$ to 53.41\% at $Z_c=128$. Thus the backend changes benefited multiple decoding sizes on the same processor without requiring a different patch for each size.

\subsection{Ablating the Probe Guidance and False-Dependence Checking Modules}
{\emergencystretch=3em\relax To distinguish the contributions of the two PAIR-V modules from the direct agent's own ability to optimize a backend, we compare four settings: the direct agent, the probe-guided opportunity discovery module alone (A only), the post-scheduling false-dependence checking module alone (B only), and the full framework (A+B). Whenever we disabled a diagnostic module, we also removed the guidance for that module from the optimization handbook. The direct agent can inspect the target RTL and the workload code at different compilation stages, generate LLVM backend patches, and iterate using correctness and cycle-count feedback. Each of the three ablations starts independently from a clean backend and uses LDPC decoding at $Z_c=384$. For each setting, Table~\ref{tab:ldpc-diagnostic-ablation} reports the lowest cycle count among correct candidates in the first eight submissions. The full-framework results come from the run reported in Section~4.2.

\begin{table}[t]
  \caption{Best LDPC decoding cycle counts by module configuration.}
  \label{tab:ldpc-diagnostic-ablation}
  \centering
  \small
  \setlength{\fboxsep}{0pt}
  \setlength{\tabcolsep}{0pt}
  \renewcommand{\arraystretch}{1}
  \newcommand{\hcell}[2]{\colorbox[HTML]{#1}{\makebox[.20\columnwidth]{\strut#2}}}
  \begin{tabular*}{\columnwidth}{@{}l@{}c@{}c@{}c@{}c@{}}
    \toprule
    \makebox[.16\columnwidth][l]{Target} & \makebox[.24\columnwidth]{Direct agent} & A only & B only & Full (A+B) \\
    \midrule
Ara & 29,290 & \hcell{FEFAF6}{29,883} & \hcell{F3BE8F}{36,867} & \hcell{B1D0E4}{\textbf{23,725}} \\
Spatz & 394,121 & \hcell{F1B37C}{512,657} & \hcell{F1B47D}{512,033} & \hcell{7CB0D2}{\textbf{267,377}} \\
Venus & 29,484 & \hcell{F2F7FB}{28,560} & \hcell{FFFFFF}{29,476} & \hcell{86B6D6}{\textbf{20,772}} \\
Saturn & 56,782 & \hcell{E1EDF5}{52,659} & \hcell{F4F8FB}{55,199} & \hcell{97C1DB}{\textbf{42,351}} \\
    \bottomrule
  \end{tabular*}\par
  \vspace{.4ex}
  {\footnotesize
   \makebox[.77\columnwidth]{35\% more cycles\hfill Same cycles\hfill 35\% fewer cycles}\par
   \noindent\hbox to \columnwidth{\hfil {\color[HTML]{EFA767}\rule{.018\columnwidth}{.55ex}}%
{\color[HTML]{F0AC70}\rule{.018\columnwidth}{.55ex}}%
{\color[HTML]{F1B179}\rule{.018\columnwidth}{.55ex}}%
{\color[HTML]{F2B782}\rule{.018\columnwidth}{.55ex}}%
{\color[HTML]{F3BC8B}\rule{.018\columnwidth}{.55ex}}%
{\color[HTML]{F4C194}\rule{.018\columnwidth}{.55ex}}%
{\color[HTML]{F5C69D}\rule{.018\columnwidth}{.55ex}}%
{\color[HTML]{F6CBA6}\rule{.018\columnwidth}{.55ex}}%
{\color[HTML]{F7D0AF}\rule{.018\columnwidth}{.55ex}}%
{\color[HTML]{F7D6B7}\rule{.018\columnwidth}{.55ex}}%
{\color[HTML]{F8DBC0}\rule{.018\columnwidth}{.55ex}}%
{\color[HTML]{F9E0C9}\rule{.018\columnwidth}{.55ex}}%
{\color[HTML]{FAE5D2}\rule{.018\columnwidth}{.55ex}}%
{\color[HTML]{FBEADB}\rule{.018\columnwidth}{.55ex}}%
{\color[HTML]{FCEFE4}\rule{.018\columnwidth}{.55ex}}%
{\color[HTML]{FDF5ED}\rule{.018\columnwidth}{.55ex}}%
{\color[HTML]{FEFAF6}\rule{.018\columnwidth}{.55ex}}%
{\color[HTML]{FFFFFF}\rule{.018\columnwidth}{.55ex}}%
{\color[HTML]{F7FAFC}\rule{.018\columnwidth}{.55ex}}%
{\color[HTML]{EEF5F9}\rule{.018\columnwidth}{.55ex}}%
{\color[HTML]{E6F0F6}\rule{.018\columnwidth}{.55ex}}%
{\color[HTML]{DDEBF3}\rule{.018\columnwidth}{.55ex}}%
{\color[HTML]{D5E6F1}\rule{.018\columnwidth}{.55ex}}%
{\color[HTML]{CDE1EE}\rule{.018\columnwidth}{.55ex}}%
{\color[HTML]{C4DCEB}\rule{.018\columnwidth}{.55ex}}%
{\color[HTML]{BCD7E8}\rule{.018\columnwidth}{.55ex}}%
{\color[HTML]{B3D1E5}\rule{.018\columnwidth}{.55ex}}%
{\color[HTML]{ABCCE2}\rule{.018\columnwidth}{.55ex}}%
{\color[HTML]{A2C7DF}\rule{.018\columnwidth}{.55ex}}%
{\color[HTML]{9AC2DC}\rule{.018\columnwidth}{.55ex}}%
{\color[HTML]{92BDDA}\rule{.018\columnwidth}{.55ex}}%
{\color[HTML]{89B8D7}\rule{.018\columnwidth}{.55ex}}%
{\color[HTML]{81B3D4}\rule{.018\columnwidth}{.55ex}}%
{\color[HTML]{78AED1}\rule{.018\columnwidth}{.55ex}}%
{\color[HTML]{70A9CE}\rule{.018\columnwidth}{.55ex}}\hfil}\par
   Shading shows the cycle change relative to the direct agent.\par}
\end{table}

\noindent\textbf{Full framework versus direct agent.} Using the original \texttt{-O3} baselines in Figure~\ref{fig:ldpc-eight-rounds}, the direct agent reduced decoding cycles by 24.34\% on Ara, 57.90\% on Spatz, 5.18\% on Venus, and 22.93\% on Saturn. Relative to the direct agent on each target, the full framework reduced cycles by a further 19.0\%, 32.2\%, 29.5\%, and 25.4\%, respectively, using the cycle counts in Table~\ref{tab:ldpc-diagnostic-ablation}. Even on Spatz, where the direct agent achieved its largest reduction, the full framework cut decoding time from 394,121 to 267,377 cycles. The number of additional queries varied across settings.

\noindent\textbf{Single-module variants versus direct agent.} On Venus, A alone reduced the decoding cycle count from 29,484 to 28,560, whereas B alone saved just eight cycles. On Saturn, both single-module variants outperformed the direct agent. By its third submission, A alone reached 52,659 cycles, 4,123 fewer than the direct agent's best result across eight submissions. The best result with B alone was 55,199 cycles. On Ara and Spatz, neither module alone outperformed the direct agent.

The Venus example in Figure~\ref{fig:venus-motivation}(b) illustrates how the two modules complement each other. Interleaving independent chains can expose overlap across execution units, but physical register reuse can introduce a write-after-read dependence between the chains. Reassigning the register removes that dependence. Conversely, if the instructions remain grouped by chain, register reassignment alone leaves the second chain in its original position. Module A helps the agent find a schedule that exposes overlap, and module B checks whether register reuse limits that overlap. With a limited number of submissions, guidance from a single module may concentrate the agent's attempts on one class of transformation and cause it to miss other optimization opportunities. With both modules enabled, PAIR-V obtained the lowest cycle count on all four targets.\par}

\subsection{Performance on Additional Workloads}
\label{sec:additional-workloads}
\begin{figure}[!t]
\centering
\begingroup\normalfont\rmfamily
\definecolor{awcomm}{HTML}{3F718D}\definecolor{awai}{HTML}{AD683E}
\definecolor{awgrid}{HTML}{D8DDDF}\definecolor{awink}{HTML}{172831}
\def\awbox#1#2#3#4#5{\put(#1,#2){{\color{#5}\rule{#3bp}{#4bp}}}}
\def\awtxt#1#2#3#4#5{\put(#1,#2){\makebox(0,0)[#3]{{\color{awink}\fontsize{#4bp}{#4bp}\selectfont #5}}}}
\setlength{\unitlength}{1bp}\resizebox{\columnwidth}{!}{%
\begin{picture}(242,235)%
\awbox{58}{225}{7}{4}{awcomm}%
\awtxt{68}{227}{l}{8}{Communication}%
\awbox{135}{225}{7}{4}{awai}%
\awtxt{145}{227}{l}{8}{AI operators}%
\awtxt{60}{211}{l}{9}{\bfseries (a) Ara}%
\awbox{59.86}{136.2}{0.28}{65.8}{awgrid}%
\awtxt{60}{130.2}{}{7.5}{0}%
\awbox{86.66}{136.2}{0.28}{65.8}{awgrid}%
\awtxt{86.8}{130.2}{}{7.5}{20}%
\awbox{113.46}{136.2}{0.28}{65.8}{awgrid}%
\awtxt{113.6}{130.2}{}{7.5}{40}%
\awtxt{57}{199}{r}{8}{Polar (64, 32)}%
\awbox{60}{196.65}{24.629}{4.7}{awcomm}%
\awtxt{85.979}{199}{l}{8}{18.38}%
\awtxt{57}{189.5}{r}{8}{Equalization}%
\awbox{60}{187.15}{16.455}{4.7}{awcomm}%
\awtxt{77.805}{189.5}{l}{8}{12.28}%
\awtxt{57}{180}{r}{8}{64-QAM demap.}%
\awbox{60}{177.65}{14.566}{4.7}{awcomm}%
\awtxt{75.916}{180}{l}{8}{10.87}%
\awtxt{57}{167.7}{r}{8}{GridSample}%
\awbox{60}{165.35}{17.621}{4.7}{awai}%
\awtxt{78.971}{167.7}{l}{8}{13.15}%
\awtxt{57}{158.2}{r}{8}{Conv3$\times$3}%
\awbox{60}{155.85}{29.708}{4.7}{awai}%
\awtxt{91.058}{158.2}{l}{8}{22.17}%
\awtxt{57}{148.7}{r}{8}{LayerNorm}%
\awbox{60}{146.35}{11.001}{4.7}{awai}%
\awtxt{72.351}{148.7}{l}{8}{8.21}%
\awtxt{57}{139.2}{r}{8}{SDPA}%
\awbox{60}{136.85}{20.408}{4.7}{awai}%
\awtxt{81.758}{139.2}{l}{8}{15.23}%
\awtxt{156}{211}{l}{9}{\bfseries (b) Venus}%
\awbox{155.86}{136.2}{0.28}{65.8}{awgrid}%
\awtxt{156}{130.2}{}{7.5}{0}%
\awbox{182.66}{136.2}{0.28}{65.8}{awgrid}%
\awtxt{182.8}{130.2}{}{7.5}{20}%
\awbox{209.46}{136.2}{0.28}{65.8}{awgrid}%
\awtxt{209.6}{130.2}{}{7.5}{40}%
\awbox{156}{196.65}{22.11}{4.7}{awcomm}%
\awtxt{179.46}{199}{l}{8}{16.50}%
\awbox{156}{187.15}{20.207}{4.7}{awcomm}%
\awtxt{177.557}{189.5}{l}{8}{15.08}%
\awbox{156}{177.65}{7.759}{4.7}{awcomm}%
\awtxt{165.109}{180}{l}{8}{5.79}%
\awbox{156}{165.35}{18.974}{4.7}{awai}%
\awtxt{176.324}{167.7}{l}{8}{14.16}%
\awbox{156}{155.85}{10.063}{4.7}{awai}%
\awtxt{167.413}{158.2}{l}{8}{7.51}%
\awbox{156}{146.35}{24.428}{4.7}{awai}%
\awtxt{181.778}{148.7}{l}{8}{18.23}%
\awbox{156}{136.85}{16.616}{4.7}{awai}%
\awtxt{173.966}{139.2}{l}{8}{12.40}%
\awtxt{60}{106}{l}{9}{\bfseries (c) Saturn}%
\awbox{59.86}{31.2}{0.28}{65.8}{awgrid}%
\awtxt{60}{25.2}{}{7.5}{0}%
\awbox{86.66}{31.2}{0.28}{65.8}{awgrid}%
\awtxt{86.8}{25.2}{}{7.5}{20}%
\awbox{113.46}{31.2}{0.28}{65.8}{awgrid}%
\awtxt{113.6}{25.2}{}{7.5}{40}%
\awtxt{57}{94}{r}{8}{Polar (64, 32)}%
\awbox{60}{91.65}{17.567}{4.7}{awcomm}%
\awtxt{78.917}{94}{l}{8}{13.11}%
\awtxt{57}{84.5}{r}{8}{Equalization}%
\awbox{60}{82.15}{11.47}{4.7}{awcomm}%
\awtxt{72.82}{84.5}{l}{8}{8.56}%
\awtxt{57}{75}{r}{8}{64-QAM demap.}%
\awbox{60}{72.65}{15.021}{4.7}{awcomm}%
\awtxt{76.371}{75}{l}{8}{11.21}%
\awtxt{57}{62.7}{r}{8}{GridSample}%
\awbox{60}{60.35}{13.467}{4.7}{awai}%
\awtxt{74.817}{62.7}{l}{8}{10.05}%
\awtxt{57}{53.2}{r}{8}{Conv3$\times$3}%
\awbox{60}{50.85}{58.116}{4.7}{awai}%
\awtxt{119.466}{53.2}{l}{8}{43.37}%
\awtxt{57}{43.7}{r}{8}{LayerNorm}%
\awbox{60}{41.35}{8.12}{4.7}{awai}%
\awtxt{69.47}{43.7}{l}{8}{6.06}%
\awtxt{57}{34.2}{r}{8}{SDPA}%
\awbox{60}{31.85}{18.586}{4.7}{awai}%
\awtxt{79.936}{34.2}{l}{8}{13.87}%
\awtxt{156}{106}{l}{9}{\bfseries (d) Spatz}%
\awbox{155.86}{31.2}{0.28}{65.8}{awgrid}%
\awtxt{156}{25.2}{}{7.5}{0}%
\awbox{182.66}{31.2}{0.28}{65.8}{awgrid}%
\awtxt{182.8}{25.2}{}{7.5}{20}%
\awbox{209.46}{31.2}{0.28}{65.8}{awgrid}%
\awtxt{209.6}{25.2}{}{7.5}{40}%
\awbox{156}{91.65}{9.956}{4.7}{awcomm}%
\awtxt{167.306}{94}{l}{8}{7.43}%
\awbox{156}{82.15}{13.561}{4.7}{awcomm}%
\awtxt{170.911}{84.5}{l}{8}{10.12}%
\awbox{156}{72.65}{9.005}{4.7}{awcomm}%
\awtxt{166.355}{75}{l}{8}{6.72}%
\awbox{156}{60.35}{27.738}{4.7}{awai}%
\awtxt{185.088}{62.7}{l}{8}{20.70}%
\awbox{156}{50.85}{38.364}{4.7}{awai}%
\awtxt{195.714}{53.2}{l}{8}{28.63}%
\awbox{156}{41.35}{30.311}{4.7}{awai}%
\awtxt{187.661}{43.7}{l}{8}{22.62}%
\awbox{156}{31.85}{31.329}{4.7}{awai}%
\awtxt{188.679}{34.2}{l}{8}{23.38}%
\awtxt{121}{5}{}{8.5}{RTL cycle reduction vs. -O3 (\%)}%
\end{picture}}%
\endgroup
\caption{RTL cycle reductions relative to each processor's original \texttt{-O3} backend for three communication and four AI workloads.}
\Description{Four panels show cycle reductions for seven workloads on Ara, Venus, Saturn, and Spatz.}
\label{fig:additional-workloads}
\end{figure}
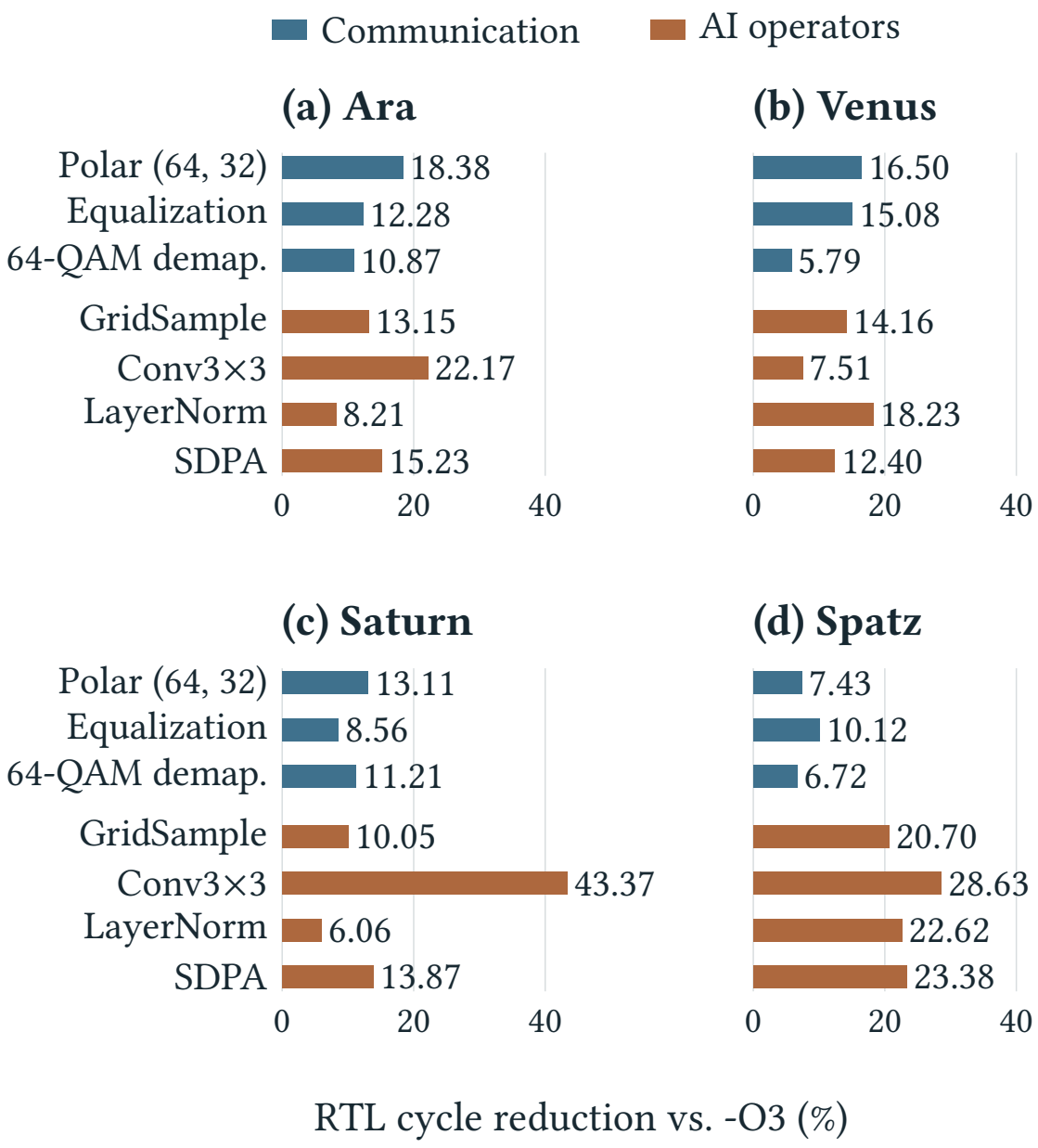

To evaluate PAIR-V beyond LDPC decoding, we measured RTL execution cycles for the three communication operators and four AI operators described in Section~4.1. On each of the four processors, all seven workloads ran in fewer cycles with the PAIR-V-optimized backend than with the original LLVM backend at \texttt{-O3} (Figure~\ref{fig:additional-workloads}).

On Ara, $3\times3$ convolution and Polar decoding saw the largest cycle reductions, at 22.17\% and 18.38\%, respectively. On Venus, LayerNorm benefited most (18.23\%), followed by Polar decoding (16.50\%). On Saturn, $3\times3$ convolution benefited most, with a 43.37\% reduction in cycle count compared with reductions of 6.06\% to 13.87\% for the other six operators. On Spatz, all four AI operators saw reductions above 20\%, ranging from 20.70\% for GridSample to 28.63\% for $3\times3$ convolution. The three communication operators also benefited, with reductions of 6.72\% to 10.12\%.

Cycle reductions for the same operator varied across target processors. The reduction for $3\times3$ convolution was larger on Saturn than on Ara. For Polar decoding, the reduction on Saturn was 13.11\%, below that on Ara. These results suggest that the scope for backend optimization depends on both the workload and the target microarchitecture. For a given workload, the microarchitecture determines which instructions can overlap, and the instruction sequence generated by the original backend influences how much of that overlap is realized. PAIR-V automatically tunes the LLVM backend for each target, helping workloads make fuller use of the vector processor's execution resources.

\section{Related Work}
{\emergencystretch=2em
\noindent\textbf{Backend construction and adaptation for specialized processors.} Prior work uses target descriptions or instruction semantics to generate backend interfaces~\cite{wang2025vega}, vectorization rules~\cite{thomas2024isaria}, and instruction-selection rules for RISC-V~\cite{vanKempen2024seal5,drescher2026isel}. For tensor accelerators, ACT~\cite{jain2025act} constructs backends from ISA descriptions, while TensorLift~\cite{gao2026tensorlift} recovers the required instruction semantics from RTL. Contour~\cite{gao2026contour} exposes hardware semantics and legality constraints through a compiler interface that lets an agent select or extend workload mappings. We start with a backend that generates legal code and ask which decisions underuse the target microarchitecture.\par}

{\emergencystretch=2em
\noindent\textbf{Diagnosing code generation opportunities through measurement.} Instruction microbenchmarks characterize latency, throughput, and execution resource usage~\cite{llvmExegesis,ritter2020pmevo,derumigny2022palmed,abel2019uops}. On RISC-V vector processors, \emph{Closer in the Gap}~\cite{shi2027closer} compares strided loads with masked unit-stride loads and identifies performance differences that compiler cost models do not fully capture. CPerfSmith~\cite{boda2026cperfsmith} detects performance differences and regressions by comparing code that different compilers or compiler versions generate for the same test program. We use target measurements to identify backend transformations worth applying to a workload. Our probes compare equivalent computations on the same processor while varying instruction order, dependence structure, or the live ranges of intermediate values. A target-independent handbook describes candidate transformations and their preconditions. The agent matches performance differences observed in the probes to recurring patterns in code generated by the baseline backend to identify which code-generation decisions are worth changing.\par}

{\emergencystretch=2em
\noindent\textbf{Register reuse and instruction scheduling.} Reusing a physical register for independent values can introduce false dependences that limit instruction scheduling. Pinter~\cite{pinter1996register} accounts for these dependences during register allocation to preserve scheduling freedom. The TOBEY compiler~\cite{blainey1994tobey} renames registers after allocation to remove false dependences before its final scheduling pass. Unison~\cite{castaneda2019unison} jointly solves register allocation and instruction scheduling under a common set of constraints. PAIR-V uses renaming to diagnose the cost of register reuse on a given target. It holds instruction order fixed, reassigns a selected value to a different register, and measures the change in full-workload cycles in RTL simulation. This comparison helps determine when a change in register use warrants a reusable backend rule.\par}

{\emergencystretch=2em
\noindent\textbf{Agent-driven compiler optimization.} Prior work studies how agents use feedback to generate or optimize accelerator kernels~\cite{hong2025autocomp,nie2026kernelcraft}, improve GPU assembly schedules for a given kernel~\cite{he2025cuasmrl}, or tune existing compiler optimization settings~\cite{li2026autopass}. Work closer to ours modifies LLVM source code directly but starts from reported optimization issues~\cite{guan2026patching,xu2026peepholebench}. Other approaches discover missed optimizations by verifying candidate peephole rules~\cite{xu2026lpo}, differentially testing generated programs~\cite{italiano2025missedsize}, or examining optimized code with the compiler's own analyses~\cite{zhang2026nativeanalyses}. Our approach connects opportunity discovery with patch generation: the agent uses performance diagnosis and workload analysis to determine which code-generation decisions to change and implements the corresponding transformations as reusable LLVM backend patches. Machine code and workload cycles guide iteration: the agent revises patches that miss the intended transformation and lowers the priority of transformations that yield no reproducible gain.\par}

\section{Conclusion}
We presented PAIR-V, a probe-guided agent for optimizing LLVM backends for vector processors. PAIR-V constructs contrastive probes based on the target RTL to identify profitable instruction sequences and checks whether physical register reuse limits their benefit in workload code. It combines these findings with recurring code patterns to implement reusable backend rules. 
In RTL simulations of four RISC-V vector processors, eight optimization rounds per target reduced LDPC decoding cycles at $Z_c=384$ by 33.20\%--71.44\% relative to each target's LLVM \texttt{-O3} baseline. On all four targets, the full agent achieved the lowest decoding cycle count among correct candidates in the first eight submissions of each setting. We also observed cycle reductions on all three additional communications kernels and all four AI inference operators across the four targets.
We plan to extend PAIR-V to a broader range of programmable domain-specific architectures with different execution and memory models. Our long-term goal is to help compiler developers realize more of each architecture's performance potential with less manual effort spent identifying, implementing, and validating backend optimizations.

\section*{AI Use}
We designed the PAIR-V framework and its optimization workflow. We used GPT-5.6 Sol as the underlying model for PAIR-V during exploratory development and GPT-6.2 Astra as the underlying model in the experiments reported in this paper.

\bibliographystyle{ACM-Reference-Format}
\bibliography{references}
\end{document}